\documentclass{llncs}
\usepackage[T1]{fontenc}
\usepackage{graphicx}
\usepackage{amsmath}
\usepackage{amssymb}
\usepackage{dsfont}
\usepackage{algorithm}
\usepackage[noend]{algpseudocode}
\usepackage{hyperref}
\usepackage{doi}
\usepackage{todonotes}
\usepackage[normalem]{ulem}
\usepackage{graphicx}
\usepackage{subcaption}
\usepackage{relsize}
\usepackage{minitoc}
\usepackage{tabularray}
\usepackage{xcolor}
\usepackage{bm}
\usepackage{array}
\newtheorem{conj}{Conjecture}
\begin{document}
\title{Verifast: Verifiable FHE as Efficient as plain XOR-free FHE\\ }
%
%
\author{Osman Biçer,
Ali Ajorian, and Christian Tschudin}
\authorrunning{Biçer and Ajorian}
%
\institute{University of Basel, Switzerland}
\maketitle              
\begin{abstract}
We propose a practical and efficient verifiable FHE scheme ``Verifast'' for boolean circuits. Building upon the construction via garbled circuits (GC) by Gennaro et al. Crypto '10. Verifast combines (a) an XOR-free FHE scheme, e.g., BFV or BGV operating on one-bit plaintext space, or FreeXOR TFHE of Chen et al. '24, and (b) a GC scheme ``MinimalistGC'', which we tailor for efficient evaluation.  The security of MinimalistGC is provably based on a new assumption ``extended one-time pad'' (EOTP) that we also define here. This simple primitive is interesting, as we show it to be fully capable to build a garbled circuit with obliviousness and authenticity properties. This contrasts sharply to previous garbled circuit research that builds upon high multiplicative complexity primitives such as pseudorandom functions. Further,  to propose a refined candidate EOTP scheme, we exploit Wagner's post-quantum secure Generalized Birthday Problem (also known as $k$-XOR) by an optimized design and a fine-tuned parameter selection. This candidate enables GC evaluation with only 1 AND gate per gate of the outsourced function.  Put together, Verifast has orders of magnitute lower evaluation cost compared to impractical state-of-the-art verifiable FHE schemes.
\end{abstract}

\section{Introduction} \label{sec:introduction}

Fully Homomorphic Encryption (FHE), first realized by Gentry~\cite{Gen09}, enables arbitrary computations on encrypted data. This capability fulfills a longstanding foundational goal of modern cryptography. Subsequent advancements have substantially improved concrete efficiency and expressiveness, yielding several distinct scheme families. TFHE~\cite{CGGI16} is optimized for bitwise operations and Boolean circuits. BGV and BFV~\cite{BV11,BGV12,FV12} support exact modular arithmetic over integers. They naturally accommodate Single Instruction, Multiple Data (SIMD) batching via ciphertext packing~\cite{SV14}. When instantiated over the binary plaintext space $\mathbb{F}_2$, they can also evaluate Boolean circuits. Finally, CKKS~\cite{CKKS17} is tailored for approximate arithmetic over real and complex numbers.

\subsection{Review of Verifiable FHE Approaches}
Because the primary envisioned application of FHE is the outsourcing of computation to an untrusted cloud, a natural question arises: how can a client efficiently verify that the returned result was computed correctly? This problem is known as \emph{verifiable FHE} (or verifiable computation on encrypted data). Gennaro, Gentry and Parno~\cite{GGP10} gave the first elegant generic solution by combining Yao’s garbled circuits with FHE. Since then, a rich line of research has explored more efficient and specialized constructions. We classify existing approaches into four main categories: homomorphic authenticators and MAC-based approaches, SNARK-over-FHE, FHE-over-SNARK, and garbled-circuit-based constructions.

\textbf{Homomorphic authenticators and MAC-based approaches.}
Gennaro and Wichs~\cite{GW13} introduced fully homomorphic message authenticators, showing how to authenticate the result of an arbitrary computation on previously authenticated data. Fiore, Gennaro and Pastro~\cite{FGP14} developed highly efficient schemes for restricted classes of functions (linear combinations, univariate polynomials, multivariate quadratics) by means of a novel homomorphic hashing technique. Fiore, Nitulescu and Pointcheval~\cite{FNP20} later improved the state of the art by supporting higher-degree computations and achieving public delegatability and public verifiability. However, these approaches face a fundamental trade-off between expressiveness and efficiency: general constructions supporting arbitrary circuits rely on heavy lattice machinery that remains far from practical, whereas efficient schemes are restricted to low-degree polynomials.

\textbf{SNARK-over-FHE.}
The SNARK-over-FHE paradigm (where SNARKs operate outside FHE) was introduced by \cite{FGP14} to prevent input-privacy leakage from revealing verification failures \cite{GGP10}. In this approach, the server generates a succinct non-interactive argument (SNARK) proving that the homomorphic operations were executed honestly over the ciphertexts. Viand, Knabenhans, and Hithnawi~\cite{VKH23} later formalized maliciously secure verifiable FHE and instantiated it with various zero-knowledge proof systems, highlighting the fundamental structural and operational mismatches that arise when proving ciphertext arithmetic. Subsequent works have aimed to bridge this gap through ring-based SNARKs such as Rinocchio~\cite{GNS23}, lattice-based SNARKs tailored to FHE maintenance operations~\cite{AtapoorBP24}, and specialized proofs for bootstrapping, including Plonky2-based approaches~\cite{TW24}, HasteBoots~\cite{HasteBoots25}, and SQUID~\cite{SQUID26}. While SNARK-over-FHE provides strong integrity and privacy guarantees, pit suffers from severe efficiency and security drawbacks. Proving polynomial arithmetic over high-degree ciphertexts incurs prohibitive prover overhead: general-purpose SNARKs require minutes to hours to prove a single TFHE bootstrapping~\cite{TW24,HasteBoots25}, and even state-of-the-art specialized systems still take 4.4–10 seconds per TFHE bootstrap~\cite{HasteBoots25,SQUID26} and up to 109 seconds (single-threaded) for CKKS bootstrapping~\cite{SQUID26}—orders of magnitude slower than sub-millisecond native evaluation. Moreover, instantiating this paradigm with pairing- or discrete-logarithm-based SNARKs sacrifices the post-quantum security inherent to lattice-based FHE, whereas post-quantum alternatives typically incur substantially larger proof sizes and verification costs.

\textbf{FHE-over-SNARK.}
Conversely, the FHE-over-SNARK paradigm places FHE outside the SNARK: after homomorphically evaluating the circuit, the server homomorphically generates a SNARK proof over the encrypted inputs and outputs~\cite{Zhang25}. Because the proof is computed against the underlying plaintexts inside FHE rather than directly over ciphertexts, this approach avoids ciphertext-arithmetic overhead and achieves substantially higher efficiency for arithmetic circuits over large prime fields $\mathbb{F}_p$~\cite{Zhang25}. Garg, Goel, and Wang~\cite{GGW24} initiated this direction by studying how to prove statements obliviously, followed by HELIOPOLIS~\cite{ACGS24} and Blind zkSNARKs~\cite{GBKSV24}, which adapted FRI-based proof systems to encrypted witnesses. Concretely, HELIOPOLIS executes FRI's commit phase for 4,096 encrypted Reed--Solomon codewords (of degree bound $2^{11}$) in 5.4 seconds with 12.3\,ms client verification~\cite{ACGS24}. Most recently, Zhang et al.~\cite{Zhang25} introduced Phalanx, an FHE-friendly SNARK built on Spartan and multilinear polynomial commitments over SIMD-packed BGV/BFV ciphertexts that lowers multiplicative depth by $3\times$ over FRI-based SNARKs, proving a $2^{20}$-gate arithmetic circuit in 2.27 hours on a single CPU core (0.68 hours for iNTT-form inputs, or roughly 2.3--7.8\,ms per gate) with 2.8-second verification. Despite these advances, FHE-over-SNARK remains poorly suited for Boolean circuits, where embedding bits into $\mathbb{F}_p$ wastes plaintext capacity and incurs conversion overhead. Moreover, because verification checks the decrypted plaintext relation rather than the ciphertexts themselves, it remains vulnerable to the verification-failure leakage attack identified by \cite{GGP10}: a malicious server can selectively corrupt ciphertexts so that whether the client accepts or rejects the proof leaks sensitive information about the underlying plaintext inputs. We highlight that \cite{Zhang25} acknowledges this as ``unavoidable 1-bit leakage gap''. Yet, it is worse than 1-bit leakage if the same computation on the same input is outsourced again even to seemingly different but behind curtains collaborating servers.

\textbf{Garbled-circuit based verifiable FHE.}
In their seminal work, \cite{GGP10} combined FHE with Yao's garbled circuits (GC) to achieve non-interactive verifiable computation. In their paradigm, a client garbles a Boolean circuit $f$ once during an offline preprocessing phase and outsources the garbled circuit $F$ once. Each time $f$ needs a new evaluation, the client generates and sends fresh FHE keys along with an FHE encryption of its input wire keys to the server. The server first encrypts and then homomorphically evaluates the GC over the encrypted keys and returns the encrypted output keys; the client decrypts these keys and verifies authenticity by checking whether they match the valid output-wire encodings generated during garbling. Building on this paradigm, \cite{MLR23} later proposed RMC-PVC, a multi-client reusable protocol leveraging multi-key homomorphic encryption so that a single encryption of a garbled circuit can be reused across multiple evaluations while allowing each client to verify its result independently

To see how this paradigm works, recall that introduced by Andrew Yao~\cite{Yao82}, GC is a foundational cryptographic primitive with broad applications across secure two-party computation~\cite{LP11,LR15}, secure multi-party computation~\cite{LPSY15,WRK17}, identity-based encryption~\cite{DG17}, verifiable outsourced computing~\cite{GGP10,MLR23}, and zero-knowledge protocols~\cite{JKO13,FNO15}. In a generic GC protocol between a garbler and an evaluator, the garbler encodes a Boolean circuit $f$ by assigning two $\ell$-bit keys\footnote{Throughout this work, $\ell \in O(\lambda)$ denotes the wire-label length for security parameter $\lambda$.} $W_i^0$ and $W_i^1$ (for truth values $0$ and $1$) to each wire $i$ and producing a garbled circuit ${F}$. Given ${F}$ and the active input keys $W_i$ corresponding to its input bit $w_i$, the evaluator processes the gates in topological order to obtain the output-wire keys.

Bellare, Hoang, and Rogaway~\cite{BHR12} formalized garbling schemes around three core security notions: \emph{privacy}, \emph{obliviousness}, and \emph{authenticity}. While privacy and obliviousness ensure that intermediate and output wire values remain hidden from the evaluator, authenticity prevents the evaluator from forging valid output-wire keys that do not correspond to honest evaluation—directly providing the integrity guarantee required for verifiable computation. We highlight that in a concurrent work, which we will make public soon, we also show that obliviousness of the GC is sufficient for preventing censoring attacks and any data leakage in case of verification failure if the client acts correctly. That is, it can reveal the failure once it happened, but it should generate the garbled circuit again from scratch to outsource the same computation again. This way, we can benefit from GC-based approach without being susceptible to such attacks that FHE-over-SNARK schemes are prone to. Notably, because garbled circuits rely solely on symmetric-key primitives, this approach natively preserves the post-quantum security of lattice-based FHE unlike most SNARK-over-FHE approaches.

Historically, GC research has focused on reducing three efficiency metrics: garbler computation, evaluator computation, and garbled circuit size. Because network bandwidth is typically the primary bottleneck in interactive two-party computation, classical optimizations such as point-and-permute~\cite{BMR90}, garbled row reduction~\cite{NPS99,PSSW09}, Free-XOR~\cite{KS08}, Half-Gates~\cite{ZRE15}, and Three-Halves~\cite{RR21} have primarily targeted minimizing garbled circuit size. In verifiable FHE, however, these priorities are inverted: the encrypted garbled circuit is transmitted only once during offline preprocessing and can be stored and amortized across multiple executions, whereas the server must run the GC evaluation algorithm \emph{homomorphically inside FHE} for every outsourced computation. Because evaluating symmetric-key primitives (such as block ciphers or hash functions) under FHE incurs orders-of-magnitude overhead compared to plain FHE execution, verifiable FHE strongly favors garbling schemes with minimal evaluator complexity over those optimized solely for compact circuit size. We highlight that all of these optimizations still require one or two pseudorandom function (PRF) or hash evaluations per non-XOR gate.  Concretely, if AES is used to instantiate the symmetric-key primitive as recommended for transciphering over Boolean-circuit-based FHE schemes~\cite{TKLP25}, even state-of-the-art homomorphic evaluations of a single AES-128 block over TFHE require $26.2$ to $32$ seconds on a single CPU core (and up to $463$ seconds when enforcing $2^{-128}$ failure probability for CPA$^D$ security)~\cite{WWL+24,BBB+25}, making a verifiable FHE evaluation thousands times slower than a plain FHE evaluation. Even if one instantiates the underlying symmetric-key primitive via a weak PRF using low-depth constructions such as the variable-density LPN candidate of Boyle et al.~\cite{BCG+20}—which achieves multiplicative depth~$1$ (in $\mathsf{AC}^0[\oplus]$) and pairs naturally with XOR-free FHE schemes—computing a single output bit still requires $\Omega(\lambda)$ AND gates for $\lambda$-bit security, resulting in $\Omega(\lambda^2)$ (tens of thousands of) homomorphic AND operations per $\ell$-bit wire label.


\subsection{Contributions}

Motivated by the absence of a practical verifiable FHE scheme for Boolean circuits, we introduce \emph{Verifast}, a post-quantum verifiable FHE framework whose homomorphic evaluation complexity matches that of plain XOR-free FHE up to a single AND gate per outsourced gate, while protecting the client against input-privacy leakage upon verification failures (provided the circuit is re-garbled after a rejection).\footnote{Throughout this work, ``XOR-freeness'' models FHE schemes in which homomorphic XOR operations incur negligible cost compared to AND gates. In practice, this holds for Free-XOR gate-bootstrapping TFHE schemes~\cite{CLW+24,AB26} as well as BGV and BFV~\cite{BV11,BGV12,FV12} instantiated over the binary plaintext space $\mathbb{F}_2$, where XOR corresponds to lightweight ciphertext addition whereas AND requires expensive multiplication and bootstrapping.} Specifically, we make the following contributions:

\begin{enumerate}
    \item \textbf{MinimalistGC from Extended One-Time Pads (EOTP).} We formalize a new, lightweight cryptographic primitive termed the \emph{Extended One-Time Pad} (EOTP), which avoids the high complexity of pseudorandom functions and cryptographic hash functions. We prove that EOTP is sufficient to construct \emph{MinimalistGC}, a garbling scheme specifically tailored for minimal evaluator complexity that achieves both \emph{obliviousness} and \emph{authenticity}—the exact security properties needed for verifiable outsourced computation.

    \item \textbf{Post-Quantum EOTP Instantiation via $k$-XOR.} We design a concrete, post-quantum candidate EOTP scheme based on Wagner's Generalized Birthday Problem (also known as the $k$-XOR problem) with carefully optimized structure and fine-tuned parameters. Under this instantiation, evaluating a garbled gate in MinimalistGC requires only a single AND operation alongside linear XOR operations.

    \item \textbf{The Verifast Verifiable FHE Protocol.} By instantiating the \cite{GGP10} paradigm with MinimalistGC and an XOR-free FHE schemes, we obtain \emph{Verifast}. Unlike existing GC-based verifiable FHE protocols that require thousands of homomorphic AND gates (or tens of seconds of homomorphic AES evaluation) per outsourced gate, Verifast requires \emph{only $1$ homomorphic AND gate evaluation per gate of the outsourced function}, achieving orders-of-magnitude speedups and bringing verifiable evaluation close to plain FHE execution.
\end{enumerate}
Table \ref{tab:vfhe-comparison} compares Verifast, SNARK-over-FHE (with and without post-quantum security), FHE-over-SNARK, and garbled-circuit-based constructions before this work.

\begin{table}[t]
\centering
\caption{Comparison of verifiable FHE approaches across efficiency and security criteria.}
\label{tab:vfhe-comparison}
\scriptsize
\setlength{\tabcolsep}{3.5pt}
\renewcommand{\arraystretch}{1.2}
\begin{tabular}{|>{\raggedright\arraybackslash}p{2.55cm}|>{\raggedright\arraybackslash}p{1.35cm}|>{\raggedright\arraybackslash}p{3.15cm}|>{\raggedright\arraybackslash}p{2.45cm}|c|c|}
\hline
\textbf{Approach} & \textbf{Circuits} & \textbf{Server Overhead} & \textbf{Proof / Client} & \textbf{PQ} & \textbf{No Leak} \\
\hline
\textbf{PQ SNARK-over-FHE} (\cite{AtapoorBP24}, \cite{TW24}, \cite{HasteBoots25}, \cite{SQUID26}) &  Boolean \& Arith.\ ($\mathbb{F}_p$) & Very high (4.4\,s~\cite{SQUID26}--10\,s~\cite{HasteBoots25} / TFHE gate) & Large proofs; higher verif. & Yes & Yes \\
\hline
\textbf{Non-PQ SNARK-over-FHE} (\cite{VKH23}, \cite{GNS23}) &  Boolean \& Arith.\ ($\mathbb{F}_p$) & Very high (ciphertext arith.) & Succinct proof; fast verif. & No$^\dagger$ & Yes \\
\hline
\textbf{FHE-over-SNARK} (\cite{GGW24}, \cite{ACGS24}, \cite{GBKSV24}, \cite{Zhang25}) & Arith.\ ($\mathbb{F}_p$) & Moderate ($\sim$2.3--7.8\,ms / gate~\cite{Zhang25}) & Moderate proof (61.4\,MB~\cite{Zhang25}) & Yes & No$^\ddagger$ \\
\hline
\textbf{Generic GC-based} (\cite{GGP10}, \cite{MLR23}) & Boolean & High ($1$--$2$ PRFs; $\ge$26.2\,s AES~\cite{WWL+24,BBB+25}) & 1-time GC; fast decrypt & Yes & Yes$^\S$ \\
\hline
\textbf{Verifast (Ours)} & Boolean & \textbf{Minimal (1 hom.\ AND / gate)} & 1-time GC; fast decrypt & \textbf{Yes} & \textbf{Yes}$^\S$ \\
\hline
\multicolumn{6}{l}{\footnotesize \textbf{PQ:} Post-quantum secure. \textbf{No Leak:} Prevents input leakage upon verification failure.}\\
\multicolumn{6}{l}{\footnotesize $^\dagger$Often requires a trusted setup.  $^\ddagger$Inherent $\ge 1$-bit leakage gap~\cite{Zhang25}.}\\
\multicolumn{6}{l}{\footnotesize $^\S$Achieved by re-garbling upon verification failure.}
\end{tabular}
\end{table}


\section{Preliminaries}

\subsection{Boolean circuits and notation.}
A Boolean circuit \(f\) is a directed acyclic graph whose vertices are fan-in-2-fan-out-1 gates, circuit inputs, and circuit outputs, and whose edges are wires. Throughout this work we use the following notation:
\begin{itemize}
  \item \(a \xleftarrow{R} B\) denotes that \(a\) is sampled uniformly at random from the set \(B\);
  \item \(a \gets B\) denotes assigning the value or output of B to a;
  \item \(\ell \in O(\lambda)\) is the key length chosen as a function of the security parameter \(\lambda\);
  \item \(f.\mathsf{Wires}\) denotes the wires of the circuit \(f\);
   \item \(f.\mathsf{Gates}\) denotes the gates of the circuit \(f\);
  \item \(f.\mathsf{Inputs}\) denotes the input wires of the circuit \(f\);
  \item \(f.\mathsf{Outputs}\) denotes the output wires of the circuit \(f\);
  \item \(g.\mathsf{Inputs}\) denotes the input wires of a gate \(g\) 
  \item \(g.\mathsf{Output}\) denotes the output wire of a gate \(g\) 
   \item \(g.\mathsf{Type}\) denotes the type of a gate \(g\) (e.g. OR, XOR, AND, etc.)
 \item \(\hat{a}\) denotes the collection of values \(a_x\) in topological order with respect to $f$ where $x\in\{i,g\}$ is an index; 
  \item for a bit string \(x\), we write \(x[i]\) for its \(i\)-th bit (starting from the LSB as bit 1 and incrementing towards the MSB);
  \item \(x\|y\) denotes the concatenation of the bit strings \(y\) to \(x\), e.g.., \(000\|111=000111\);
   \item \(rev(x)\) denotes the mirroring of the bit string $x$, e.g., $rev(10010)=01001$;
   \item $\neg{b}$ denotes the inverse of a bit $b$, i.e., $\neg{b}=1-b$ 
   \item $p(x)$ denotes the parity of $x$, which is calculated as $\displaystyle\bigoplus_{i=1}^{\ell}x[i]$ for an $\ell$-bit $x$;
\end{itemize}

\subsection{One-time Pad, One-Way Funtion, and Pseudorandom Function}

We briefly recall some basic cryptographic primitives used throughout this paper, see~\cite{KatzLindell} for formal definitions.

\textbf{One-Way Function (OWF).}
A function \(f:\{0,1\}^n\to\{0,1\}^m\) is one-way if it is easy to compute but hard to invert. Formally, for every probabilistic polynomial-time adversary \(\mathcal{A}\),
\[
\Pr_{x\leftarrow\{0,1\}^n}\bigl[\mathcal{A}(f(x))\in f^{-1}(f(x))\bigr] \le \mathsf{negl}(n).
\]
One-way functions are the minimal assumption for the existence of most cryptographic primitives.

\textbf{Pseudorandom Function (PRF).}
A family of functions \(\{F_k\}_{k\in\{0,1\}^\lambda}\) is a pseudorandom function if it is efficiently computable and indistinguishable from a truly random function. That is, for every probabilistic polynomial-time distinguisher \(\mathcal{D}\) with oracle access,
\[
\bigl|\Pr[\mathcal{D}^{F_k}(1^\lambda)=1] - \Pr[\mathcal{D}^{R}(1^\lambda)=1]\bigr| \le \mathsf{negl}(\lambda),
\]
where \(k\leftarrow\{0,1\}^\lambda\) and \(R\) is a uniformly random function with the same domain and range. PRFs can be constructed from any one-way function via the classical GGM construction, albeit with significant efficiency overhead.

\textbf{One-Time Pad (OTP).}
The one-time pad is an information-theoretically secure encryption scheme. Given a message \(m\in\{0,1\}^\ell\) and a uniformly random key \(k\in\{0,1\}^\ell\) of the same length, the ciphertext is computed as
\[
c = m \oplus k.
\]
Decryption recovers \(m = c \oplus k\). The scheme is perfectly secret provided the key is used only once and is chosen uniformly at random.

\subsection{The $k$-XOR Problem}

First studied by Wagner \cite{wagner2002generalized} In the $k$-XOR (or generalized birthday) problem over $\mathbb{F}_2^n$, given $k$ lists $L_1, \dots, L_k \in (\mathbb{F}_2^\ell)^N$ and a target $t\in \mathbb{F}_2^\ell$, the goal is to find a tuple $(x_1, \dots, x_k) \in L_1 \times \dots \times L_k$ such that $\bigoplus_{i=1}^k x_i = t$  holds \footnote{The most common definition of the problem sets $t=0^\ell$, but the one we give here is equivalent.}. The computational hardness of this problem is governed by its \emph{density} $d$, defined as the ratio of the search space bit-length to the target bit-length:
\begin{equation*}
    d = \frac{k \log_2 N}{\ell}.
\end{equation*}
When $d > 1$, the overabundance of expected solutions ($N^k / 2^\ell \gg 1$) enables subexponential tree-based merging algorithms such as Wagner's $k$-tree method~\cite{wagner2002generalized}. Conversely, in the low-density regime---particularly below the $d < 0.9408$ threshold established for integer subset-sum variants---structural and lattice-based reductions solve instances efficiently~\cite{lagarias1985solving,coster1992improved}. Consequently, the problem is conjectured to achieve its peak hardness in the balanced regime around $d \approx 1$ (specifically $0.94 \lesssim d \lesssim 1.1$, where $\Theta(1)$ solutions are expected), where generic attacks require exponential time via representation techniques~\cite{howgrave2010new,becker2011improved}.

\subsection{Garbled Circuits}

This work follows the garbling-scheme abstraction of Bellare, Hoang, and Rogaway~\cite{BHR12}. A garbling scheme consists of the following algorithms:
\begin{itemize}
  \item \(\mathsf{Garble}\): On input \(1^\ell\) and a Boolean circuit \(f\), output a garbled circuit \(\hat{F}\), encoding information \(\hat{e}\), and decoding information \(\hat{d}\).
  \item \(\mathsf{Encode}\): On input encoding information \(\hat{e}\) and a plaintext input \(\hat{x}\), output a garbled input \(\hat{X}\).
  \item \(\mathsf{GCEvaluate}\): On input a circuit \(f\), a garbled circuit \(\hat{F}\), and a garbled input \(\hat{X}\), output a garbled output \(\hat{Y}\).
  \item \(\mathsf{Decode}\): On input decoding information \(\hat{d}\) and a garbled output \(\hat{Y}\), output a plaintext output \(\hat{y}\) (or \(\bot\)).
\end{itemize}

\begin{definition}[Correctness]
A garbling scheme is correct if for every circuit \(f:\{0,1\}^n\to\{0,1\}^m\) and every input \(x\in\{0,1\}^n\),
\[
f(x)=\mathsf{Decode}\bigl(\hat{d},\mathsf{GCEvaluate}(f,\hat{F},\mathsf{Encode}(\hat{e},x))\bigr)
\]
holds for every execution \((\hat{F},\hat{e},\hat{d})\gets\mathsf{Garble}(1^\ell,f)\).
\end{definition}

We recall the ``authenticity'' and ``obliviousness'' notions from~\cite{BHR12}, while ignoring ``privacy'' of it as it is not needed for verifiable FHE. In the definitions below, \(\Phi\) denotes a side-information function that captures the information about \(f\) that may be leaked (e.g., circuit topology or size).

\textbf{Authenticity.}
Authenticity ensures that a party given a garbled circuit and a garbled input cannot produce a garbled output that decodes to a value other than the correct output (or \(\bot\)). In other words, the evaluator cannot forge a valid output encoding.

\begin{definition}[Authenticity]
A garbling scheme has authenticity if for every PPT adversary \(\mathcal{A}\), every circuit \(f:\{0,1\}^n\to\{0,1\}^m\), and every input \(x\in\{0,1\}^n\), there exists a negligible function \(\mathsf{n}\) such that
\begin{align*}
\Pr\Bigl[
  &\hat{Y}\neq\mathsf{GCEvaluate}(f,\hat{F},\hat{X})
  \;\wedge\;
  \mathsf{Decode}(\hat{d},\hat{Y})\neq\bot
  \;\colon\\
  &\quad(\hat{F},\hat{e},\hat{d})\gets\mathsf{Garble}(1^\ell,f),\;
  \hat{X}\gets\mathsf{Encode}(\hat{e},x),\;
  \hat{Y}\gets\mathcal{A}(\hat{F},\hat{X})
\Bigr]
\leq\mathsf{n}(\lambda).
\end{align*}
\end{definition}

\textbf{Obliviousness.}
Obliviousness is a stronger secrecy notion: the garbled circuit and garbled input reveal nothing about the circuit or input, not even the output. The evaluator does not receive the decoding information, and the simulator is not given the output value.

\begin{definition}[Obliviousness (simulation-based)]
A garbling scheme has obliviousness with respect to side-information function \(\Phi\) if for every PPT adversary \(\mathcal{A}\) there exists a PPT simulator \(\mathcal{S}\) such that for every circuit \(f\) and input \(x\),
\[
\bigl(\hat{F},\hat{X}\bigr)
\;\approx_c\;
\mathcal{S}\bigl(1^\ell,\Phi(f)\bigr),
\]
where \((\hat{F},\hat{e},\hat{d})\gets\mathsf{Garble}(1^\ell,f)\) and \(\hat{X}\gets\mathsf{Encode}(\hat{e},x)\).
\end{definition}
\subsection{XOR-free Fully Homomorphic Encryption} \label{XOR}

\textbf{Generic FHE.} This work follows the fully homomorphic encryption (FHE) notation of the previous works \cite{BV11,BGV12,MS22} with only a slight modification for simplicity (by abstracting out bit encryptions as encryptions of arbitrary strings). Formally, an FHE scheme consists of the polynomial time algorithms $\mathsf{ (KeyGen,Enc, Dec, Eval)}$, which are  defined as follows:

$\mathsf{KeyGen}(1^\lambda)\rightarrow(pk, evk, sk)$: The key generation algorithm takes as input a unary security parameter $1^\lambda$, and outputs the FHE public, evaluation, and secret keys $(pk,evk,sk)$. $pk$ and $evk$ are public. $sk$ is kept as the secret key, as in the conventional public key encryption schemes. \newline

$\mathsf{Enc}_{pk}(pt)\rightarrow{ct}$: The encryption algorithm takes as input an FHE public key $pk$ and a plaintext $pt$. It outputs the ciphertext  ${ct}$. \newline

$\mathsf{Dec}_{sk}({ct}) \rightarrow {pt}$: The decryption algorithm takes as input an FHE secret key $sk$ and a ciphertext ${ct}$. It outputs the plaintext ${pt}$. \newline

$\mathsf{Eval}_{evk}(f,CT)\rightarrow CT'$: The homomorphic evaluation algorithm takes as input an FHE public key ${pk}$, a function $f$, and a ciphertext set $CT$ for the inputs of $f$. It outputs the ciphertext set $CT'$ of the output of $f$. \newline
\noindent

The scheme is assumed to be CPA-secure: an encryption of adversarially chosen $m_0$ is computationally indistinguishable from an encryption of adversarially chosen $m_1$ given the public and evaluation keys. It is also fully homomorphic: evaluation is compact (output size depends only on the number of output bits and the security parameter) and correct (decrypting the result of a homomorphic evaluation yields the same value as evaluating the circuit on the decrypted inputs).

\textbf{XOR-freeness.} Building on the FHE definition above, we now specialize the notion to \emph{XOR-free FHE}. Our goal is essentially to provide a single framework for solutions that use FHE, without worrying about what is the state-of-the-art FHE scheme for Boolean circuits. As long as the FHE scheme has a very low XOR evaluation cost compared to the evaluation costs of non-linear AND gates, it directly benefits from designs built in this framework. Actually, this framework realizes a functionally complete set of operations in which three of the four basic gates incur essentially no cost (apart from ordinary ciphertext arithmetic), while all computational expense is concentrated in a single non-linear gate.

An XOR-free FHE scheme is an FHE scheme whose homomorphic evaluation algorithm \(\mathsf{Eval}\) is expressed exclusively in terms of the following four elementary operations. We give each operation a concise name and define it formally.

\begin{itemize}
    \item \(\mathsf{Add}_{pt\text{-}ct}(pt,ct)\rightarrow ct'\)
    \quad (plaintext--ciphertext XOR).\\
    On input a public plaintext bit \(pt\in\{0,1\}\) and a ciphertext \(ct\) encrypting a bit \(m\), outputs a ciphertext \(ct'\) that encrypts \(pt\oplus m\).

    \item \(\mathsf{Mul}_{pt\text{-}ct}(pt,ct)\rightarrow ct'\)
    \quad (plaintext--ciphertext AND).\\
    On input a public plaintext bit \(pt\in\{0,1\}\) and a ciphertext \(ct\) encrypting a bit \(m\), outputs a ciphertext \(ct'\) that encrypts \(pt\cdot m\).

    \item \(\mathsf{Add}_{ct\text{-}ct}(ct_1,ct_2)\rightarrow ct'\)
    \quad (ciphertext--ciphertext XOR).\\
    On input two ciphertexts \(ct_1\) and \(ct_2\) encrypting bits \(m_1\) and \(m_2\) respectively, outputs a ciphertext \(ct'\) that encrypts \(m_1\oplus m_2\).

    \item \(\mathsf{Mul}_{ct\text{-}ct}(ct_1,ct_2)\rightarrow ct'\)
    \quad (ciphertext--ciphertext AND).\\
    On input two ciphertexts \(ct_1\) and \(ct_2\) encrypting bits \(m_1\) and \(m_2\) respectively, outputs a ciphertext \(ct'\) that encrypts \(m_1\cdot m_2\).
\end{itemize}

Any Boolean circuit can be rewritten as a composition of these four operations. In an XOR-free FHE scheme the first three operations---\(\mathsf{Add}_{pt\text{-}ct}\), \(\mathsf{Mul}_{pt\text{-}ct}\) and \(\mathsf{Add}_{ct\text{-}ct}\)—are realized by inexpensive ciphertext arithmetic (addition or multiplication by a public constant) and therefore incur only negligible cost. Consequently the sole expensive primitive is \(\mathsf{Mul}_{ct\text{-}ct}\). The overall cost of evaluating a circuit is therefore essentially proportional to the number of ciphertext--ciphertext AND gates it contains; all XOR gates and all gates involving a public plaintext bit are treated as free.

Although a truly costless XOR (i.e., a scheme in which \(\mathsf{Add}_{ct\text{-}ct}\) has literally zero noise growth and zero computational overhead for an unbounded number of successive applications) is impossible, the XOR-free abstraction remains useful for several reasons. In many practical FHE schemes the concrete cost of an XOR already lies many orders of magnitude below that of an AND. This is the case, for example, for BGV and BFV when the plaintext modulus is taken to be \(2\) (so that addition coincides with XOR over \(\mathbb{F}_2\)). The same trend is visible in the TFHE line of work: recent constructions allow roughly \(128\) successive XOR evaluations before a bootstrapping is required, whereas every AND still necessitates an immediate bootstrapping~\cite{CLW+24,AB26}. While the precise numerical gap between XOR and AND continues to evolve with algorithmic improvements, the qualitative asymmetry persists. The XOR-free model therefore serves as a clean reminder of the circuit-design strategy that is optimal for FHE evaluation: minimize the number of AND gates (i.e., the multiplicative complexity) even at the expense of a large number of XOR gates. Of course, to quantify the practical benefit, then one can implement a concrete FHE scheme and measure the resulting reduction in evaluation cost.

\subsection{Verifiable FHE with Garbled Circuits} \label{GenVFHE}
Gennaro et al. propose a verifiable FHE scheme \cite{GGP10} by combining a generic FHE scheme with a garbled circuit scheme with obliviousness and authenticity. The proposed scheme has a basic setting where a client wants to repeatedly outsource the computation of the same function $f$ to a server that has higher computation resources. The aim is to ensure the privacy of inputs (itself achievable by FHE) and verifiability of computation (itself achievable via garbled circuits).   We briefly describe the protocol of \cite{GGP10}  as below. Note that $\overbrace{A}$ denotes FHE encryption of $A$ under the key for $i$-th execution, which we also use in Section \ref{sec_verifast}.

\begin{enumerate}
    \item In the preparation stage, the client, taking the role of the ``garbler'' in the GC protocol, garbles $F,e,d \gets  \mathsf{Garble}(1^\lambda,f)$ and obtains the garbled circuit $F$ along with the corresponding input keys $e$ and output keys $d$. The client sends $F$ to the cloud server.
    \item Whenever the client wants to compute the function $y_i=f(x_i)$ on a new input $x_i$, he first encodes $x_i$ into its corresponding garbled input keys $X_i$ (one key per input bit) based on the garbling scheme, i.e.  ${X_i}\gets  \mathsf{Encode}(x_i,e)$. Next, he generates fresh keys $(pk_i,sk_i,evk_i)\gets  \mathsf{KeyGen}(1^{\lambda})$. Using the newly generated public key $pk$, he encrypts the input tags, producing  $\overbrace{X_i}\gets  \mathsf{Enc}_{pk_i}({X_i})$. Finally, he sends the tuple $(pk_i,evk_i, \overbrace{X_i})$ to the cloud server.
    \item Using the public key $pk_i$, the cloud server first encrypts the garbled circuit $\overbrace{F}\gets  \mathsf{Enc}_{pk}(F)$. It then homomorphically evaluates the garbled circuit on input tags $\overbrace{X_i}$ by running $\overbrace{Y_i}\gets  \mathsf{Eval}_{evk_i}\big(\mathsf{GCEvaluate},(\overbrace{F},\overbrace{X_i})\big)$. The server sends $\overbrace{Y_i}$ to the client,
    \item The client decrypts ${Y_i}\gets \mathsf{Dec}_{sk_i}(\overbrace{Y_i})$ to obtain the output tags of the garbled circuit evaluation. It then runs the decoding algorithm of the garbled circuit $y_i\gets  \mathsf{Decode}({Y_i})$ to obtain the output. If the decoding algorithm fails (i.e. valid output tags are not received), the client detects miscomputation.
\end{enumerate}

Table \ref{vfhe_gennaro} summarizes the protocol flow.

\begin{table}[t] 
\centering
\footnotesize
\begin{tabular}{ccc} 
\vspace{7pt} \underline{\quad\quad\quad\quad\quad\textbf{Client}\quad\quad\quad\quad\quad} & & \underline{\quad\quad\quad\quad\textbf{Cloud Server}\quad\quad\quad\quad} \\ \vspace{7pt}
   & {{\{Preparation\}}}&  \\
$F,e,d \gets \textsf{Garble}(1^\lambda,f)$ & & \\
&$\underrightarrow{\quad\quad\quad\quad\quad  F \quad\quad\quad\quad\quad}$&   \vspace{7pt} \\
& {{\{$i$-th Exec.(input $x_i$)\}}}&  \vspace{7pt} \\ 
$(pk_i,sk_i,evk_i)\gets \textsf{KeyGen}(1^{\lambda})$ & & \\
${X_i}\gets \textsf{Encode}(x_i,e)$ & & \\
$\overbrace{X_i}\gets \textsf{Enc}_{pk_i}({X_i})$ & & \\
&$\underrightarrow{\quad\quad (pk_i,evk_i, \overbrace{X_i}) \quad\quad}$&  \\
& &  $\overbrace{F}\gets \textsf{Enc}_{pk_i}(F)$ \\
& & $\overbrace{Y_i}\gets \textsf{Eval}_{evk_i}\big(\mathsf{GCEvaluate},(\overbrace{F},\overbrace{X_i})\big)$\\
&$\underleftarrow{\quad\quad\quad\quad\quad \overbrace{Y_i} \quad\quad\quad\quad}$&  \\
${Y_i}\gets \textsf{Dec}_{sk_i}(\overbrace{Y_i})$ & & \\
$y \gets \textsf{Decode}(Y_i,d)$ & & \\
   \end{tabular}
\caption{The generic verifiable FHE construction from garbled circuits \cite{GGP10}} \label{vfhe_gennaro}
\end{table}

\cite{MLR23} further optimizes this scheme by using a multi-key FHE scheme, s.t., the server encrypts $\overbrace{F}\gets  \mathsf{Enc}_{pk}(F)$ only once with the initial public key $pk$. Then, during $i$-th execution, the cloud server can run multi-key homomorphic evaluation to obtain $\overbrace{Y_i}$ being able to reuse $\overbrace{F}$. 
\section{New Primitive: Extended One-Time Pad (EOTP)}

We start by defining a simple primitive that we call extended one-time pad (EOTP). The EOTP definition is a minimalist primitive, very close to a one-time pad yet sufficient to build a garbled circuit. An EOTP scheme has three algorithms $(\mathsf{EOTP.Setup},\mathsf{EOTP.Gen}, \mathsf{EOTP.Eval})$ defined as follows:

$\mathsf{EOTP.Setup}: 1^{\ell} \rightarrow sp$: This is an algorithm that is run once for $\mathsf{EOTP}$ lifetime to obtain the parameters $sp$.

$\mathsf{EOTP.Gen}: (a_0,b_0,a_1,b_1)\rightarrow aux$: This algorithm allows defining EOTP adaptively based on the keys $a_0$, $b_0$, $a_1$, and $b_1$ of size $\lambda$.

$\mathsf{EOTP.Eval}:(a,b,sp,aux) \rightarrow \{0,1\}^{\lambda }$: The EOTP execution algorithm takes two keys of size $\lambda$ and outputs a pseudorandom value of size $\lambda$.

We define the security requirement in Def. \ref{EOTPDef}.
\begin{definition}[Extended One-Time Pad (EOTP)] \label{EOTPDef}
Let \(\lambda\in\mathbb{N}\) be the security parameter. 
A tuple of algorithms \((\mathsf{EOTP.Setup},\mathsf{EOTP.Gen},\mathsf{EOTP.Eval})\) is an 
\emph{Extended One-Time Pad} if it is efficiently computable, and if for every 
PPT adversary \(\mathcal{A}\) the following advantage is negligible in \(\lambda\):
$$
\Biggl|
\Pr\Bigl[
  \mathcal{A}\bigl(
    a_x,b_y,sp,aux,\rho_{x,\neg{y}},\rho_{\neg{x},y},\rho_{\neg{x},\neg{y}}
  \bigr)=1
\Bigr]-\Pr\Bigl[
  \mathcal{A}\bigl(
    a_x,b_y,sp,aux,r_1,r_2,r_3
  \bigr)=1
\Bigr]
\Biggr|,
$$
where the probabilities are taken over
\[
\begin{aligned}
&a_0,b_0,a_1,b_1\xleftarrow{R}\{0,1\}^\lambda,\\
&sp \gets \mathsf{EOTP.Setup}(1^\ell),\\
&aux\gets\mathsf{EOTP.Gen}(a_0,b_0,a_1,b_1),\\
&x,y\xleftarrow{R}\{0,1\},\\
&r_1,r_2,r_3\xleftarrow{R}\{0,1\}^\lambda
\end{aligned}
\]
and over the internal coins of \(\mathcal{A}\). Here, $\rho_{i,j}$ denotes $\mathsf{EOTP.Eval}(a_i,b_j,sp,aux)$.
\end{definition}

We would like to highlight that our EOTP definition constitutes a function which has an intermediary hardness between one-time pad and pseudorandom function. However, it is much closer to a one-time pad with very limited pseudorandomness. Note that in the security definition, we can remove the last terms given to the adversary $\mathcal{A}$, i.e., $ \mathsf{EOTP.Eval}(a_{\neg{x}},b_y)$ and $r_{3}$, and the definition can directly be satisfied with a one-time pad. Actually, this inadequacy of OTP itself and the adequacy of PRFs led the previous works to build garbled circuit schemes on top of PRFs. This was not a problem for garbled circuit design in the conventional sense, as PRFs are fast components when evaluated on plaintexts. However, when it comes to building a verifiable FHE from it, every single gate of the PRF would matter tremendously, rendering the obtained solution impractical. 

\section{MinimalistGC: Our Garbling Scheme from an EOTP Scheme}
\subsection{Construction}
Given an EOTP scheme, we build MinimalistGC as in Table \ref{our_garbling}. We highlight that our gate garbling algorithm $\mathsf{GG}$ can garble any fan-in-2 fan-out-1 gate $\mathsf{OP}$. So, the natural candidates as input $\diamond$ include AND, OR, NAND, NOR, XOR, and XNOR. MinimalistGC benefits from the point-and-permute garbling \cite{BMR90}, as can be seen in the way $D$-values are ordered at the output of $\mathsf{GG}$. Further, $\mathsf{GG}$ first carries input wire tags by XORing them with $T_a$ and $T_b$ for provable security based only on the existence of an EOTP scheme, as we show in Sec. \ref{Sec}. 
\begin{table}[ht]
\centering
\footnotesize
\begin{tabular}{|lll|} 
\hline
\textbf{procedure} $\mathsf{GG}(1^\ell,(W_i^0,W_i^1)\text{ for }i\in\{a,b,c\},$ & & \textbf{procedure} $\mathsf{GCEvaluate}(f,\hat{F},\hat{X})$: \\
 \quad\quad\quad\quad\quad\quad\quad$\diamond,sp):$ & & \quad \textbf{for} $i\in{f}.\mathsf{Inputs}$ \textbf{do} \\
\quad $T_a, T_b \xleftarrow{R}\{0,1\}^\ell,\{0,1\}^\ell$ & & \quad\quad$W_i\gets X_i$ \\
  \quad \textbf{for} $\alpha\in \{a,b\}$ and $\beta\in \{0,1\}$ \textbf{do}& & \quad \textbf{for} each gate $g\in f.\mathsf{Gates}$ \{in topo. order\} \textbf{do} \\
  \quad\quad$V_\alpha^\beta \gets W_\alpha^\beta \oplus T_\alpha $& & \quad\quad $(a,b),c\gets g.\mathsf{Inputs},g.\mathsf{Output}$ \\
 \quad $aux\gets \mathsf{EOTP.Gen}(V_a^0,V_b^0,V_a^1,V_b^1)$ & & \quad\quad $(aux,T_a,T_b,D_{0,0},D_{0,1},D_{1,0},D_{1,1})\gets F_g$ \\
\quad \textbf{for} $t_a\in\{0,1\}$ and $t_b\in\{0,1\}$ \textbf{do} & &\quad\quad $V_a \gets T_a \oplus W_a$ \\
\quad\quad $D_{{p}(V_a^{t_a}),{p}(V_b^{t_b})}\gets$ & & \quad\quad $V_b \gets T_b \oplus W_b$ \\
\quad\quad\quad $\mathsf{EOTP.Eval}( V_a^{t_a},V_b^{t_b},sp,aux )\oplus W_c^{t_a\diamond t_b}$ & & \quad\quad $W_c\gets\mathsf{EOTP.Eval}(V_a,V_b,sp,aux)\oplus D_{{p}(V_a),{p}(V_b)}$ \\
\quad \textbf{return} $(aux,T_a,T_b,D_{0,0},D_{0,1},D_{1,0},D_{1,1})$ & & \quad \textbf{for} $i\in{f}.\mathsf{Outputs}$ \textbf{do} \\
& & \quad\quad $Y_i\gets W_i$ \\
\textbf{procedure} $\mathsf{Garble}(1^\ell,f)$ & & \quad \textbf{return} $\hat{Y}$ \\
\quad \textbf{for} each wire $i\in f.\mathsf{Wires}$ \textbf{do} & & \\
\quad\quad $W_i^0,W_i^1\xleftarrow{R}\{0,1\}^\ell,\{0,1\}^\ell$ & & \textbf{procedure} $\mathsf{Encode}(\hat{e},\hat{x})$: \\
\quad\quad \textbf{if} ${p}(W_i^0)={p}(W_i^1)$ \{parities must differ\}& & \quad parse $(e_i^0,e_i^1)\gets e_i$ \\
\quad\quad\quad $W_i^1[1]\gets 1-{W_i^1[1]}$ & & \quad $X_i\gets e_i^{x_i}$ \\
\quad $sp \gets \mathsf{EOTP.Setup}(1^{\ell})$& & \quad \textbf{return} $\hat{X}$ \\
\quad \textbf{for} each gate $g\in f.\mathsf{Gates}$ \textbf{do} & & \\
\quad\quad $(a,b),c,\diamond\gets g.\mathsf{Inputs},g.\mathsf{Output}, g.\mathsf{Type}$& & \textbf{procedure} $\mathsf{Decode}(\hat{d},\hat{Y})$: \\
\quad\quad $F_g\gets\mathsf{GG}(1^\ell,(W_i^0,W_i^1)\text{ for }i\in\{a,b,c\},$ & & \quad \textbf{for} $d_i\in\hat{d}$ \textbf{do} \\
 \quad\quad\quad\quad\quad\quad\quad  $\diamond,sp)$& & \quad\quad parse $(h_0,h_1)\gets d_i$ \\
\quad \textbf{for} $i\in f.\mathsf{Inputs}$ \textbf{do} & & \quad\quad \textbf{if} $Y_i=h_0$ \textbf{then} $y_i\gets 0$ \\
\quad\quad $e_i\gets(W_i^0,W_i^1)$ & & \quad\quad \textbf{else if} $Y_i=h_1$ \textbf{then} $y_i\gets 1$ \\
\quad \textbf{for} $i\in f.\mathsf{Outputs}$ \textbf{do} & & \quad\quad \textbf{else} \textbf{return} $\bot$ \\
\quad\quad $d_i\gets(W_i^0,W_i^1)$ & & \quad \textbf{return} $\hat{y}$ \\
\quad \textbf{return} $(\hat{F},\hat{e},\hat{d})$ & & \\
\hline
\end{tabular}
\caption{MinimalistGC: Our EOTP-based garbling scheme.}
\label{our_garbling}
\end{table}

\subsection{Security} \label{Sec}

\textbf{Generic Implication of Authenticity from Obliviousness.} We work with projective garbling schemes in the sense of~\cite{BHR12}: for every wire \(i\) the encoding information contains a pair of keys \((W_i^0,W_i^1)\) and the garbled input for bit \(b\) on that wire is exactly \(W_i^b\).

\begin{definition}[Explicit projective schemes]
A projective garbling scheme is called \emph{explicit} if the following three conditions hold.

\begin{enumerate}
\item \textbf{Gate locality.}
The garbled circuit \(\hat{F}\) consists of a collection of independent gate tables, one per gate, prepared only from the input and output wire key pairs as the input data.

\item \textbf{Fresh key sampling.}
All wire keys are sampled independently and uniformly. In particular, the two keys of any output wire of a sub-circuit are independent of the keys appearing in any other disjoint sub-circuit.

\item \textbf{Simulator blindness.}
Any obliviousness simulator \(\mathcal{S}\), on input \(1^\ell\) and side-information \(\Phi(f)\) only, produces gate tables whose ciphertexts are computationally indistinguishable from encryptions of uniform random strings (i.e., they do not decrypt to a consistent output key under any of the four possible input-key pairs with non-negligible probability).
\end{enumerate}
\end{definition}

\begin{theorem}
Let \(G\) be an explicit projective garbling scheme. If \(G\) is oblivious (simulation-based, with respect to any side-information function \(\Phi\) that at least reveals the topology), then \(G\) is authentic.
\end{theorem}

\begin{proof}
We prove the contrapositive. Suppose \(G\) is not authentic. Then there exist a circuit \(f\), an input \(x\), and a PPT adversary \(\mathcal{A}\) such that
\[
\Pr\bigl[\hat{Y}'\neq\hat{Y}\;\land\;\mathsf{Decode}(\hat{d},\hat{Y}')\neq\bot\bigr]
\]
is non-negligible, where \((\hat{F},\hat{e},\hat{d})\gets\mathsf{Garble}(1^\ell,f)\), \(\hat{X}\gets\mathsf{Encode}(\hat{e},x)\) and \(\hat{Y}'\gets\mathcal{A}(\hat{F},\hat{X})\).

By projectivity the forged \(\hat{Y}'\) differs from the honest output encoding in at least one output wire \(i\); on that wire \(\mathcal{A}\) has produced the opposite key \(W_i^{1-b}\) where \(b\) is the correct output bit. Call this event \(\mathsf{Forge}_i\); it occurs with non-negligible probability.

Now define the circuit
\[
f'(x_1,x_2)=f(x_1)\;\mathsf{AND}\;f(x_2)
\]
(the two copies of \(f\) are disjoint). Let \(g\) be the final AND gate of \(f'\) and let \(a,b\) be its two input wires (the output wires of the two copies of \(f\)).

Consider an obliviousness adversary \(\mathcal{B}\) for \(f'\) that does the following:
\begin{enumerate}
\item Receive a challenge pair \((\hat{F}',\hat{X}')\).
\item Interpret the two sub-circuits as garbled copies of \(f\) and run \(\mathcal{A}\) on each of them (using the corresponding portions of \(\hat{X}'\)).
\item If both runs produce a forged key on the wire that feeds \(g\), \(\mathcal{B}\) now holds both keys of wire \(a\) and both keys of wire \(b\).
\item \(\mathcal{B}\) attempts to decrypt all four entries of the AND-gate table \(T_g\) under the four possible key pairs. It outputs 1 if exactly one entry decrypts to a well-formed key and the other three fail; otherwise it outputs 0.
\end{enumerate}

By the fresh-key-sampling property the two copies are independent, so both forgeries succeed simultaneously with non-negligible probability. On a real garbling of \(f'\) the gate-locality property guarantees that exactly one of the four ciphertexts decrypts correctly. On a simulated garbling the simulator-blindness property guarantees that no ciphertext decrypts to a consistent key except with negligible probability. Consequently \(\mathcal{B}\) distinguishes the real view from the simulated view with non-negligible advantage, contradicting obliviousness of \(G\). Thus authenticity must hold.
\end{proof}

 \begin{theorem}[Obliviousness]
If \(\mathsf{EOTP}\) satisfies the security definition given above, then the MinimalistGC scheme of Table~\ref{our_garbling} is oblivious (simulation-based) with respect to any side-information function \(\Phi\). That is, for every PPT adversary \(\mathcal{A}\) there exists a PPT simulator \(\mathcal{S}\) such that for every circuit \(f\) and every input \(x\),
\[
(\hat{F},\hat{X})\;\approx_c\;\mathcal{S}(1^\ell,\Phi(f)),
\]
where \((\hat{F},\hat{e},\hat{d})\gets\mathsf{Garble}(1^\ell,f)\) and \(\hat{X}\gets\mathsf{Encode}(\hat{e},x)\).
\end{theorem}

\begin{proof}
We explicitly construct the simulator and then prove indistinguishability via a hybrid argument.

\paragraph{Simulator \(\mathcal{S}(1^\ell,\Phi(f))\).}
On input \(1^\ell\) and \(\Phi(f)\) (which reveals the topology of \(f\)) the simulator proceeds as follows:
\begin{enumerate}
\item For every wire \(i\) sample \(W_i^0,W_i^1\xleftarrow{R}\{0,1\}^\ell\) and force opposite parity exactly as in \(\mathsf{Garble}\).
\item Sample \(sp\gets\mathsf{EOTP.Setup}(1^\ell)\).
\item For every gate \(g\) with input wires \(a,b\) and output wire \(c\):
\begin{itemize}
\item Sample \(T_a,T_b\xleftarrow{R}\{0,1\}^\ell\).
\item Compute \(V_\alpha^\beta\leftarrow W_\alpha^\beta\oplus T_\alpha\) for \(\alpha\in\{a,b\}\), \(\beta\in\{0,1\}\).
\item Compute \(aux\gets\mathsf{EOTP.Gen}(V_a^0,V_b^0,V_a^1,V_b^1)\).
\item Sample four independent uniform strings \(D_{0,0},D_{0,1},D_{1,0},D_{1,1}\xleftarrow{R}\{0,1\}^\ell\).
\item Output the garbled gate \((aux,T_a,T_b,D_{0,0},D_{0,1},D_{1,0},D_{1,1})\).
\end{itemize}
\item For each input wire \(i\) sample a random bit \(b_i\xleftarrow{R}\{0,1\}\) and set \(\hat{X}_i\leftarrow W_i^{b_i}\).
\item Output \((\hat{F},\hat{X})\).
\end{enumerate}

\paragraph{Hybrid argument.}
Let \(G=\{g_1,\dots,g_{|G|}\}\) be the gates of \(f\) in topological order. Define hybrids \(H_0,H_1,\dots,H_{|G|}\) as follows.

\begin{itemize}
\item \textbf{Hybrid \(H_0\) (real experiment).}
Run the honest algorithms \(\mathsf{Garble}(1^\ell,f)\) and \(\mathsf{Encode}(\hat{e},x)\). All wire labels, $sp$, all \(T\)-values, all \(aux\) values and all four \(D\)-values of every gate are generated exactly according to the construction. The active input labels placed in \(\hat{X}\) correspond to the true input \(x\).

\item \textbf{Hybrid \(H_g\) (for \(g=1,\dots,|G|\)).}
Identical to \(H_{g-1}\), except that for gate \(g_g\) the three \emph{inactive} \(D\)-values are replaced by independent uniform random strings of length \(\ell\). The \emph{active} \(D\)-value of the same gate is left unchanged (it continues to equal \(\mathsf{EOTP.Eval}(V_a^{x_a},V_b^{x_b},sp,aux)\oplus W_c^{x_a\,\mathsf{OP}\,x_b}\)).
\end{itemize}

\paragraph{Computational indistinguishability \(H_{g-1}\approx_c H_g\).}
Fix an arbitrary gate \(g\) with input wires \(a,b\) and output wire \(c\). Let \(x_a,x_b\in\{0,1\}\) be the active bits that reach wires \(a\) and \(b\) under the true input \(x\). By the EOTP security definition the three inactive evaluations
\begin{align*}
&\mathsf{EOTP.Eval}(V_a^{x_a},V_b^{\neg{x}_b},sp,aux),\\
&\mathsf{EOTP.Eval}(V_a^{\neg{x}_a},V_b^{x_b},sp,aux),\\
&\mathsf{EOTP.Eval}(V_a^{\neg{x}_a},V_b^{\neg{x}_b},sp,aux)
\end{align*}
are computationally indistinguishable from three independent uniform strings, given the active keys \(V_a^{x_a}\) and \(V_b^{x_b}\), $sp$ and \(aux\). Consequently, the three inactive \(D\)-values of the gate are computationally indistinguishable from uniform random strings (the fixed labels \(W_c^{\cdot}\) are simply absorbed into the uniform strings).

A direct reduction to the EOTP security game establishes the claim: the reduction samples all wire labels and all other gates honestly, embeds the EOTP challenge into the three inactive positions of the current gate, and outputs the resulting view \((\hat{F},\hat{X})\). The reduction is perfect, and the advantage multiplies by at most \(1\) per gate. Hence
\[
H_{g-1}\;\approx_c\;H_g.
\]

\paragraph{Final hybrid \(H_{|G|}\).}
After all computational steps, every gate has three uniform inactive \(D\)-values while the single active \(D\)-value that lies on the real evaluation path remains correctly formed. The active input labels in \(\hat{X}\) are still those corresponding to the true input \(x\).

\paragraph{Statistical equivalence \(H_{|G|}\equiv\mathcal{S}(1^\ell,\Phi(f))\).}
In hybrid \(H_{|G|}\) a distinguisher that receives the view \((\hat{F},\hat{X})\) can evaluate the circuit along the active path: starting from the known active input labels, it successively opens each active \(D\)-value and recovers the corresponding active intermediate wire labels.

Because every pair of wire labels \((W_i^0,W_i^1)\) was sampled uniformly subject only to the parity constraint, the sequence of recovered active labels is distributed exactly as a collection of independent uniform strings (subject only to parity). Moreover, for every gate the three inactive entries of the \(D\)-table are already independent uniform strings and are independent of the active path.

Consequently the entire collection of garbled gates is distributed identically to a collection in which \emph{every} entry of every \(D\)-table is an independent uniform string. The marginal distribution on the active input labels \(\hat{X}\) is likewise identical to the distribution obtained by sampling a random bit per input wire.

This is precisely the output distribution of the simulator \(\mathcal{S}\). Therefore
\[
H_{|G|}\;\equiv\;\mathcal{S}(1^\ell,\Phi(f)).
\]

\paragraph{Conclusion.}
Combining the computational hybrid steps with the final statistical equivalence yields
\[
\mathsf{Real}_{f,x}\;=\;H_0\;\approx_c\;H_{|G|}\;\equiv\;\mathcal{S}(1^\ell,\Phi(f)).
\]
The overall distinguishing advantage is at most \(|G|\) times the advantage against \(\mathsf{EOTP}\). This completes the proof of obliviousness.
\end{proof}

\section{An EOTP Proposal Inspired by the Generalized Birthday Problem}

In this section, we build a candidate EOTP inspired by the generalized birthday ($k$-XOR) problem. Recall that for hardness assumption the density requirement should hold $d \approx 1$. Although there is a large parameter selection range where this problem is conjectured hard, our design necessitates $N=4$ and $\ell=2k$, satisfying $d \approx 1$. However,  now $k$ needs to be asymptotically of the same order as $\ell$, while in many applications \cite{jafargholi20163sum,agrawal2024ksum} of the $k$-XOR problem in the literature, $k$ is considered a small number (e.g., 3). Fortunately, the recent work by Tang et al. \cite{TangSG26} investigates the hardness of $k$-XOR problem when $k\in O(\ell)$, and provides an ``ISD algorithm'' as the fastest one for both the worst-case and the average-case to date. It solves the problem with our parameter selection $N=4$ and $\ell=2k$ in $0.2\ell \in O(\ell)$ time. As it is still an exponential function, we assume this is still hard enough in the modern cryptographic sense.

For simplicity, we formulate the $k$-XOR problem as a  one-way function (OWF) $f_M:\{0001,0010,0100,1000\}^{\ell/2}\rightarrow \{0,1\}^\ell$ defined as in Table \ref{kXOROWF}. Not that the matrix $M$ that is generated by $f.\mathsf{Setup}(1^\ell$ corresponds to the lists $L_1 \times \dots \times L_k$. Also, $f_M(\cdot)$ takes its inputs as chunks of 4-bit one-hot values, to represent the selection process by bitwise operations. We highlight that the use of the same $M$ at each OWF computation does not cause any security breach. Soon, we will add a proof to show that any PPT algorithm that inverts $f_M(\cdot)$ with non-negligible probability can be used to solve $k$-XOR in polynomial time.
\begin{table}[t]
\centering
\begin{tabular}{|p{0.34\textwidth} p{0.48\textwidth}|}
\hline
\textbf{procedure} $f.\mathsf{setup}(1^{\ell})$: &
\textbf{procedure} $f_M(x_1,\ldots,x_{\ell/2})$:\\
\quad \textbf{for} $i\in\{1,\ldots,\ell/2\}$ \textbf{do} &  \quad\{each $x_i$ is a 4-bit one-hot string.\}
 \\
\quad\quad \textbf{for} $j\in\{1,\ldots,4\}$ \textbf{do} & \quad \textbf{return} $\displaystyle\bigoplus_{i=1}^{\ell/2}\bigoplus_{j=1}^{4} x_i[j]\times m_{i,j}$
\\
\quad\quad\quad $m_{i,j}\xleftarrow{R}\{0,1\}^{\ell}$ &
\\
\quad\quad \textbf{end for} &
\\
\quad \textbf{end for} &
\\
\quad \textbf{return} $M=(m_{i,j})$ &
\\
\hline
\end{tabular}
\caption{The one-way function from $k$-XOR.}
\label{kXOROWF}
\end{table}

Our EOTP scheme that uses the one-way function $f_M(\cdot)$ is given in Table \ref{EOTP}. While it could be possible to build EOTP from a one-way function, the literature discourages us from this. Starting from a one-way function wtih circuit size \(s\) and number of inputs $n$, the best black-box constructions of a PRG already incur a polynomial multiplicative overhead, producing a circuit of size \(\tilde{O}(s \cdot n^{3})\) due to the large number of calls to the underlying OWF~\cite{HRV10,VZ12}. Composing with the GGM construction~\cite{GGM86} further multiplies the size by the PRF input length $m$, resulting in an overall multiplicative blow-up of \(\tilde{O}(n^{3} \cdot m)\). Even for regular OWFs $\Omega(n/\log n) $ calls remain necessary~\cite{HS12,YuLW13,MazorZhang21}. Due to these lower bounds, we do not build our proposal provable from the $k$-XOR problem, and we do not have a direct reduction to the $k$-XOR or any other well-established problem. Instead we directly assume the hardness of our EOTP proposal formalized by Conjecture \ref{EOTPcon}. 

\begin{conj}[Our EOTP proposal] \label{EOTPcon}
Our proposal in Table \ref{EOTP} is an EOTP scheme that satsifies Definition \ref{EOTPDef}.
\end{conj}
We will provide evidence for this hardness in the updated version of this manuscript. Here, we see the advantage of our earlier EOTP definition. Although it is easy to show that the scheme in Table \ref{EOTP} is not a PRF or a hash function, a garbled circuit scheme can be securely built on top of it as long as Conjecture \ref{EOTPcon} holds.
\begin{table}[h] \label{EOTP}
\centering
\begin{tabular}{|lll|} 
\hline
\textbf{procedure} $\mathsf{EOTP}.\mathsf{Setup}(1^{\ell}):$ & &
\textbf{procedure} $\mathsf{EOTP}.\mathsf{Gen}(a_0, b_0, a_1, b_1):$ \\
\quad $M\gets f.\mathsf{setup}(1^{\ell})$ & &
\quad $i\gets p(a_0)$ \\
\quad \textbf{return} $sp=M$ & &
\quad $j\gets p(b_0)$ \\
 & &
\quad $K_{i,j} \xleftarrow{R} \{0001,0010,0100,1000\}^{\ell/2}$ \\
\textbf{procedure} $\mathsf{EOTP.Eval}(a,b,sp,aux)$: & &
\quad $C_{i,j} \gets K_{i,j} \oplus \Big(\big(a_0\oplus b_0\big) || \big(a_0\oplus rev(b_0)\big)\Big)$ \\
\quad $i\gets p(a)$ & &
\quad $K_{i,\neg{j}} \xleftarrow{R} \{0001,0010,0100,1000\}^{\ell/2}$ \\
\quad $j\gets p(b)$ & &
\quad $C_{i,\neg{j}} \gets K_{i,\neg{j}} \oplus \Big(\big(a_0\oplus b_1\big) || \big(a_0\oplus rev(b_1)\big)\Big)$ \\
\quad $K \gets C_{i,j} \oplus \Big(\big(a\oplus b\big) || \big(a\oplus rev(b)\big)\Big)$ & &
\quad $K_{\neg{i},j} \xleftarrow{R} \{0001,0010,0100,1000\}^{\ell/2}$ \\
\quad \textbf{return} $f_M(K)$ & &
\quad $C_{\neg{i},j} \gets K_{\neg{i},j}  \oplus \Big(\big(a_1\oplus b_0\big) || \big(a_1\oplus rev(b_1)\big)\Big)$ \\
 & &
\quad $K_{\neg{i},\neg{j}} \xleftarrow{R} \{0001,0010,0100,1000\}^{\ell/2}$ \\
 & &
\quad $C_{\neg{i},\neg{j}} \gets K_{\neg{i},\neg{j}}  \oplus \Big(\big(a_1\oplus b_1\big) || \big(a_1\oplus rev(b_1)\big)\Big)$ \\
 & &
\quad \textbf{return} $aux=(C_{0,0},C_{0,1},C_{1,0},C_{1,1})$ \\
\hline
\end{tabular}
\caption{Our EOTP proposal from $k$-XOR based one-way function $f$.} \label{EOTP}
\end{table}

\section{Verifast: Fast Verifiable Homomorphic Evaluation of the Garbled Circuit}\label{sec_verifast}

In this section, we conclude our verifiable FHE scheme construction, Verifast. Implementing the generic method provided in Section \ref{GenVFHE}, Verifast combines MinimalistGC scheme in Table \ref{our_garbling} instantiated with our $ k$-XOR-inspired EOTP proposal in Table \ref{EOTP} with an XOR-free FHE scheme as in Section \ref{XOR}. In fact, what we should only show is how the server shouldevlauate $\mathsf{GCEvaluate}$ homomorphically in an efficient manner, this is the main bottleneck of the whole protocol.  Then, when an XOR-free FHE scheme is used, the efficiency is naturally tailored to the minimization of the number of $\mathsf{Mul}_{ct-ct}$ operations. Here, we achieve one $\mathsf{Mul}_{ct-ct}$ operation per gate of the outsourced function -- so $g$-many AND gate evaluations for an outsourced function with $g$-many gates, almost the same efficiency without verifiability. 

The evaluator evaluates homomorphically $\mathsf{GCEvaluate}$ each garbled gate in topological order with encrypted wire keys. Hence, before evaluation of a gate $g$, the evaluator has the ciphertexts $(\overbrace{W_a[1]},\ldots,\overbrace{W_a[\ell]})$ and $(\overbrace{W_b[1]},\ldots,\overbrace{W_b[\ell]})$. The evaluator also has $F_g=\big(aux= (C_{0,0},C_{0,1},C_{1,0},C_{1,1}),T_a,T_b,D_{0,0},$ $D_{0,1},D_{1,0},D_{1,1}\big)$ and the matrix $sp=M$ in plaintext. We highlight that the First, the evaluator simply computes $\overbrace{V_x[i]}\gets \mathsf{Add}_{pt\text{-}ct} (T_x[i],\overbrace{W_x[i]})$ for all $(x,i)$ s.t. $x\in\{a,b\}$, $i\in\{1,\ldots,\ell\}$. Now, the evaluator should execute the evaluation step $W_c\gets\mathsf{EOTP.Eval}(sp,aux,V_a,V_b)\oplus D_{{p}(V_a),{p}(V_b)}$ of $\mathsf{GCEvaluate}$ homomorphically to obtain $(\overbrace{W_c[1]},\ldots,\overbrace{W_c[\ell]})$ as below:

\begin{enumerate}
\item The evaluator computes the parity bit ciphertext $\overbrace{p(V_a)}$ via $\mathsf{Add}_{ct\text{-}ct}$ operations on $(\overbrace{V_a[1]},\ldots,\overbrace{V_a[\ell]})$. The evaluator also computes  $\overbrace{p(V_b)}$ via $\mathsf{Add}_{ct\text{-}ct}$ operations on $(\overbrace{V_b[1]},\ldots,\overbrace{V_b[\ell]})$.
\item \textbf{The non-trivial step.} Using the parity bit ciphertexts $\overbrace{p(V_a)}$ and $\overbrace{p(V_b)}$ and the plaintext $F_g$, the evaluator should select $(\overbrace{C_{p(V_a),p(V_b)}[1]},\ldots,\overbrace{C_{p(V_a),p(V_b)}[\ell]})$ and $(\overbrace{D_{p(V_a),p(V_b)}[1]},$ $\ldots,\overbrace{D_{p(V_a),p(V_b)}[\ell]})$ homomorphically from $(C_{0,0},C_{0,1},C_{1,0},C_{1,1})$ and $(D_{0,0},D_{0,1},D_{1,0},D_{1,1})$, respectively. In the $\mathsf{GCEvaluate}$ presentation given in Table \ref{our_garbling}, these two selections take place at different steps with some other steps between them. However, our aim with the presentation there was to base the security of the garbled circuit scheme on the EOTP primitive. Here, these two selections are performed with a combined operation, which is possible as they do not have each other to take place as a precondition. Also, this is more efficient due to the commonality of selection bits.

Further, we implement these two selections with a circuit that requires only 1 $\mathsf{Mul}_{ct\text{-}ct}$ execution. We provide the algorithm the evaluator will follow for evaluation rather than the circuit for simplicity of implementation as below:
\begin{enumerate}
\item The evaluator first converts $\overbrace{p(V_a)}$ and $\overbrace{p(V_b)}$ into a ciphertext of a one-hot 4-bit vector. That is, it computes the following system of equations in the homomorphic domain:
\begin{enumerate}
\item $A_{1,1}\gets {p}(W_a)\wedge {p}(W_b)$
\item $A_{1,0}\gets A_{1,1}\oplus {p}(W_a)$
\item $A_{0,1}\gets A_{1,1}\oplus {p}(W_b)$
\item $A_{0,0}\gets A_{1,0}\oplus {p}(W_b) \oplus1$
\end{enumerate}
This can be done by the following operations:
\begin{enumerate}
\item $\overbrace{A_{1,1}}\gets \mathsf{Mul}_{ct\text{-}ct} (\overbrace{{p}(W_a)}, \overbrace{{p}(W_b)})$
\item $\overbrace{A_{1,0}}\gets  \mathsf{Add}_{ct\text{-}ct} (\overbrace{A_{1,1}}, \overbrace{{p}(W_a)})$
\item $\overbrace{A_{0,1}}\gets  \mathsf{Add}_{ct\text{-}ct} (\overbrace{A_{1,1}}, \overbrace{{p}(W_b)})$
\item $\overbrace{A_{0,0}}\gets \mathsf{Add}_{pt\text{-}ct}(1,\mathsf{Add}_{ct\text{-}ct} (\overbrace{A_{1,0}}, \overbrace{{p}(W_b)}))$
\end{enumerate}
Note that throughout the whole operation, only here should the evaluator compute an AND gate homomorphically to compute $A_{1,1}$ at Step (i).
\item Using $\overbrace{A_{0,0}}$, $\overbrace{A_{0,1}}$, $\overbrace{A_{1,0}}$, $\overbrace{A_{1,1}}$, and $(C_{0,0},C_{0,1},C_{1,0},C_{1,1})$, the evaluator then computes $\overbrace{C_{p(V_a),p(V_b)}[i]}$ for $i\in\{1,\ldots,2\ell\}$ via plaintext-to-ciphertext multiplications  and ciphertext-to-ciphertext addtions as follows. For all $i\in\{1,\ldots,2\ell\}$:
\begin{enumerate}
 \item $\overbrace{E_{0,0}[i] }\gets \mathsf{Mul}_{pt\text{-}ct}(C_{0,0}[i], \overbrace{A_{0,0}})$,
  \item $\overbrace{E_{0,1}[i] }\gets \mathsf{Mul}_{pt\text{-}ct}(C_{0,1}[i], \overbrace{A_{0,1}})$,
  \item $\overbrace{E_{1,0}[i] }\gets \mathsf{Mul}_{pt\text{-}ct}(C_{1,0}[i], \overbrace{A_{1,0}})$,
  \item $\overbrace{E_{1,1}[i] }\gets \mathsf{Mul}_{pt\text{-}ct}(C_{1,1}[i], \overbrace{A_{1,1}})$,
  \item $\overbrace{E[i]}\gets \mathsf{Add}_{ct\text{-}ct} \big(\mathsf{Add}_{ct\text{-}ct}(\overbrace{E_{0,0}[i]},\overbrace{E_{0,1}[i]}), \mathsf{Add}_{ct\text{-}ct}(\overbrace{E_{1,0}[i] },\overbrace{E_{1,1}[i]})\big)$.
 \end{enumerate}
 We highlight that $E[i]= C_{p(V_a),p(V_b)}[i]$ for all $i\in\{1,\ldots,2\ell\}$, so the selection from $C$-values has already taken place. 
 \item The evaluator then computes $\overbrace{D_{p(V_a),p(V_b)}[i]}$ for $i\in\{1,\ldots,\ell\}$ by using $\overbrace{A_{0,0}}$, $\overbrace{A_{0,1}}$, $\overbrace{A_{1,0}}$, $\overbrace{A_{1,1}}$, and $(D_{0,0},D_{0,1},D_{1,0},D_{1,1})$ the same way as it computed $\overbrace{C_{p(V_a),p(V_b)}[i]}$ for $i\in\{1,\ldots,2\ell\}$ in Step (b). Note that $C$-values are twice the size of $D$-values. We delegate deducing its details to the reader.
 \end{enumerate}
 \item The evaluator continues computation of $\mathsf{EOTP.Eval}$ on encrypted input. The evaluator sets $$\overbrace{K[i]}\gets \mathsf{Add}_{ct\text{-}ct}\big( \overbrace{C_{p(V_a),p(V_b)}[i]}, \mathsf{Add}_{ct\text{-}ct}(\overbrace{V_a[i]},\overbrace{V_b[i]}) \big)$$ $$\overbrace{K[i+\ell]}\gets \mathsf{Add}_{ct\text{-}ct}\big( \overbrace{C_{p(V_a),p(V_b)}[i+\ell]}, \mathsf{Add}_{ct\text{-}ct}(\overbrace{V_a[i]},\overbrace{V_b[\ell-i]}) \big)$$ for $i\in\{1,\ldots,\ell\}$.
 \item The evaluator divides $\overbrace{K[i]}$s into $\ell/2$ of 4-ciphertext chunks to compute $f_M(K)$ homomorphically. Namely, parse $\overbrace{x_i[j]}\gets \overbrace{K[4i-4+j]}$ for all $(i,j)$ s.t. $j\in\{1,2,3,4\}$ and $i\in\{1,\ldots,\ell/2\}$. Then, the evaluator computes $$\overbrace{n_{i,j}[k]}\gets \mathsf{Mul}_{pt\text{-}ct}(m_{i,j}[k],\overbrace{x_i[j]})$$ for all $(m_{i,j}, k)$ such that $m_{i,j}\in M$ and $k\in\{1,\ldots,\ell\}$. Now, the evaluator computes $\overbrace{B[k]}\gets\mathcal{ADD}_{i=1}^{\ell/2}\text{ }\mathcal{ADD}_{j=1}^{4} \overbrace{n_{i,j}[k]}$ for $k\in\{1,\ldots,\ell\}$, where $\mathcal{ADD}$ denotes the aggregate $\mathsf{Add}_{ct\text{-}ct}$ operation, similar to $\sum$ notation for aggregate sum.
 \item The evaluator outputs $\overbrace{W_c[i]} \gets \mathsf{Add}_{ct\text{-}ct}(\overbrace{B[i]},\overbrace{D_{p(V_a),p(V_b)}[i]})$ for $i\in\{1,\ldots,\ell\}$.
\end{enumerate}

\bibliographystyle{alpha}
\bibliography{main.bib}
\appendix

\end{document}